\RequirePackage{amsthm}
\documentclass{birkmult}

\usepackage{amssymb}
\usepackage{amsmath}
\usepackage{hyperref}
\usepackage{amsfonts}
\usepackage{tikz-cd}

\usepackage[capitalise]{cleveref} 
\usepackage{csquotes}

\usepackage[colorinlistoftodos]{todonotes} 
\todostyle{tofix}{color=red,inline}
\todostyle{tocheck}{color=orange,inline}
\todostyle{toexplore}{color=cyan,inline}

\usepackage{float}
\usepackage{tikz-cd}

 \newtheorem{corollary}{Corollary}
 
 \newtheorem{proposition}{Proposition}
 \theoremstyle{definition}
 \newtheorem{definition}{Definition}
 \theoremstyle{remark}
 
 \newtheorem{example}{Example}
 \numberwithin{equation}{section}

\begin{document}

\vspace{0.5cm}

\title[]{Revisiting the Behavior of Opposition Relations under Translation\newline \large An Institutional Model-Theoretic Approach}
 \vspace{0.5cm}

\author[F.Skarpelos]{Foivos Skarpelos}
\thanks{Supported by NTUA E.L.K.E PhD scholarship}
\address{Department of Mathematics, School of Applied Mathematical and Physical Science, National Technical University of Athens. 9 Iroon Polytechniou str, 15772, Zografou, Greece}
\email{f-skarp@hotmail.com}

\author[P.Stefaneas]{Petros Stefaneas}
\address{Department of Mathematics, School of Applied Mathematical and Physical Science, National Technical University of Athens. 9 Iroon Polytechniou str, 15772, Zografou, Greece}
\email{petrosstefaneas@gmail.com}

\keywords{Institution Theory, Abstract Model Theory, Square of Opposition}

\date{June 15, 2025}

\begin{abstract}
Facing the multitude of different versions of geometries of opposition, there have been recent attempts to understand the Square of Opposition in the categorical framework of Institutional Model Theory (or Institution-Independent Model Theory). Those attempts aim at a unifying framework of reference for the Square of Opposition to be treated in, utilizing a higher level of abstraction. The aim of this paper is to expand on those attempts in two directions. In the first direction, we will attempt to transfer the relations corresponding to the closure of opposition and implication semantics constructed by Smessaert and Demey to the institutional setting, and understand them in terms of classes of models. In the second direction, we will study the behavior of the square of opposition under translation inside a logical system (i.e signature morphisms), and under translation between different logical systems (i.e institution comorphisms). We will attempt to construct a typology of those behaviors, corresponding to the partition of possible oppositional states two sentences can be in, considering both opposition and implication relationships.
\end{abstract}

\maketitle

\section{Introduction}
During the second half of the 20th century, following the works of Vasiliev, Sesmat and Blanche, there was a revitalization of research on the Aristotelian Square of Opposition and Opposition theory in general. At the same time, Béziau's research on the Square, trying to construct and ground paraconsistent negation, had a vital role in the explosion of non-classical logics with a non-classical negation. The result is a multitude of different versions of geometries of opposition.\par
Facing this multitude, \cite{kiouvrekis} investigates how can the various squares be compared. Kiouvrekis, Stefaneas, and Vandoulakis in \cite{kiouvrekis} have utilized the wider framework of Institution Theory (for general reference see \cite{diaconescubook}). Institution Theory was introduced by Goguen and Burstall \cite{goguen}. It is a categorical approach to abstract model theory developed to deal with the explosion of varying logical systems developed for and used in computer science and formal specification. Its abstract characteristics enable the comparison and uniform treatment of different logical systems independently of their concrete characteristics.\par
In this paper we will attempt to further the results of \cite{kiouvrekis} in two directions. One is extending the institution-theoretic notions or modalities of opposition by formulating the combinatorial closure of their semantics (first constructed by \cite{smessaert}) in the institutional framework, and then researching their behavior in respect to the Galois connection of syntax and semantics, which is a defining feature of institution theory. This will be the subject of the second section. Such extensions of the framework achieve two objectives. On the one hand, by utilizing the closures of semantics, \cite{smessaert} have constructed a complete typology of the relations between two sentences. On the other hand, by extending the framework to classes of models (and all the possible set-theoretic combinations), we are able to refocus from the particularities of sentences and to describe the opposition relations independently of those. \emph{We will limit the scope of our work to logical systems that respect the law of excluded middle and principle of non-contradiction, as the complicated relationship of the nature of the opposition relations with paracomplete (and paraconsistent) logics \cite{beziau2025} would imply a completely different inquiry.}\par
The other direction, conducted in the third section will be a study on the behavior of the square under changes in notation within a fixed but arbitrary logic. It has been claimed in \cite{kiouvrekis} that either the square is preserved, or it collapses to a trivial line between $\phi,\lnot\phi$. We inquire on the conditions that lead to each, attempting to construct an exhaustive typology, and the reasons behind this. We will complete the typology of the square's behavior under translation by uncovering two more cases other than preservation and collapse.\par
In Section 4 we further those results by expanding the inquiry from signature morphisms in the same institution to morphisms between institutions. The results are structurally similar, but the importance of \emph{Dual} relations, i.e the institution-theoretic abstraction of opposition and implication relations to sets of models satisfying each sentence, will be underlined as a more general apparatus than the more syntax-flavored one encountered usually. \par

The preservation (or non-preservation) through translation discusses various interesting concepts. Preservation -under conditions- of opposition relations (in the non-trivial situation) implies an independency-from-notation for the relations themselves, and opens a discussion on how they relate to the structure of logical systems themselves. Furthermore, the trivial cases in which there is non-preservation, may open a discussion on the existential prerequisites of translation itself. In both cases, the appropriate frame of reference (or level of abstraction) within the various opposition relations "reside" (while being encountered as an expression in lower levels of abstraction) is an interesting, at least, question - as those relations treat objects from vastly different levels of abstraction: from just a pair of sentences, to characterizations of different classes of logics\footnote{Characteristically Béziau's correlation of the notions of contradiction, contrariety, and subcontrariety, to different types of logical system as defined by their negation (classical, paracomplete, paraconsistent).\cite{beziau2025}}.

As is evident from the above, our approach, especially when typologizing translation (i.e signature morphisms) is a rather structural one: It is generally considered \cite{moretti} that the square of opposition carries itself as an embodiment of the opposition of two traditions (roughly the Aristotelian and Platonic, corresponding to the primacy of Logic over Mathematics and vice versa), in its unity of a Logical framework, and a Geometric object corresponding to each other, without any notion of ontological priority. Our approach considers the algebraic formulations of this concept and expands them to where it is permitted (algebraically) to expand by constructing a complete typology on what "can" exist, as well as the expectation that results in Logic and Geometry will arise.

\subsection{Aristotelian Square of Opposition}
Aristotle's arguments while studying the functions and modalities of (classical) negation in \textit{On Interpretation} and \textit{Prior Analytics} have marked the birth of a formal Theory of Opposition. Those arguments are an integral part and represent a condensation of a major break with philosophical and epistemological traditions and schools of thought in various levels: 1. With Plato, in the rejection of the ontological primacy\footnote{We allow ourselves use of the term "primacy", as Aristotle would not have been considered by modern terms to break completely with Plato's dualism, i.e be considered a materialist.} of Ideas, which in mathematics can be seen as a move to a lighter stance on object-realism. 2. With the Sophist movement, as the rigorous study of negation, was a means to the struggle against relativism outside of mathematics, in the argumentative sphere, which in modern terms can be understood as a general struggle against irrationalism. 3. With Megareans, and necessitarianism.\cite{moretti} \par
The most famous object of study in this field is the Square of Opposition. It consists of a geometrical "representation" of the different functionalities of negation in argumentation both in natural and formal language. However, one must use the word "representation" with caution, away from its usual signification which carries a notion of "externality" or "posteriority" to the object. On the contrary, the geometrical "representation" seems to be innate to the notion of logical oppositions (and its evolution, as we will explain in the next paragraph). The history of the square itself, is a history of the tension between the primacy of formal expression championed by Aristotelianism, and a role of geometry that is not reducible to a "reflection" or a "representation", bringing back the spectre of Platonic "True" objects.\par
In the 20th century, the alterations of the semantics of particular negative (lower right corner of the square), building on structural gaps in Aristotelian tradition, first by Vasil'ev and then by Sesmat and Blanche led to the revitalization of active research in the field. The combined introduction of modal operators, and Béziau's research on paraconsistent negation led to a line of research that has produced a multitude of different geometries. Examples include the triangle of Vasil'ev, the Sesmat-Blanche Hexagon, the logical cube, Béziau's logical octagon, and the Moretti's logical n-dimensional bi-simplexes. A historical-philosophical overview (including the above) is included in \cite{moretti}.\newline\par
The traditional Square of Opposition\footnote{The traditional square has the well-known existential import $\exists xS(x)$ as an added condition in order to hold. We will talk about various general existence conditions later in the framework we build.} is the following:\newline \smallbreak
\begin{tikzcd}
A: \text{All S are P.} \arrow[rrr, "Contrariety", no head, dashed] \arrow[ddd, "Subalternation"'] \arrow[rrrddd, no head]     &  &  & E: \text{No S is P.} \arrow[ddd, "Subalternation"] \\
                                                                                                                                                      &  &  &                                                                         \\
                                                                                                                                                      &  &  &                                                                         \\
I: \text{Some S are P.} \arrow[rrr, "Subcontrariety"', no head, dotted] \arrow[rrruuu, "Contradiction" description, no head] &  &  & O: \text{Some S are not P.}                      
\end{tikzcd}
\smallbreak
The four points of the square, $A$ (\textit{Universal Affirmative}), $E$ (\textit{Universal Negative}), $I$ (\textit{Particular Affirmative}), $O$ (\textit{Particular Negative}) represent the four set theoretic propositions denoted above. Among them there are four kinds of relations:\par
The relation of \emph{contradiction} (represented as a continuous line), is defined for two sentences that cannot be true together, and cannot be false together. The pairs $A-O$ and $E-I$ are contradictory. The relation of \emph{contrariety}  (represented as an intermittent line), is defined for two sentences that cannot be true together, but can be false together. The pair $A-E$ is in contrariety. The relation of \emph{sub-contrariety} (represented as a dotted line), is defined for two sentences that can be true together, but cannot be false together. The pair $I-O$ is in subcontrariety. The relation of \emph{subalternation} (represented as an arrow) is directed, and is defined for a sentence called the \emph{superaltern} (origin of the arrow) and a sentence called the \emph{subaltern} (destination of the arrow), such that the superaltern can be true only when the subaltern is true. $A$ is the superaltern of $I$ and $E$ is the superaltern of $O$.\newline

Examples of the square in First Order Logic (with the usual existential import of a non-empty domain of variables), Propositional Logic, and Modal Logic (with at least Axiom D)\newline
\begin{center}
\begin{tikzcd}
\forall x Px \arrow[dd] \arrow[rrdd, no head] \arrow[rr, no head, dashed] &  & \forall x\lnot Px \arrow[dd] \arrow[lldd, no head] &  & p\land q \arrow[rr, no head, dashed] \arrow[dd] \arrow[rrdd, no head] &  & \lnot(p\lor q) \arrow[dd] &  & \square p \arrow[dd] \arrow[rr, no head, dashed] \arrow[rrdd, no head] &  & \square\lnot p \arrow[dd] \arrow[lldd, no head] \\
                                                                          &  &                                                    &  &                                                                       &  &                           &  &                                                                        &  &                                                 \\
\exists x Px \arrow[rr, no head, dotted]                                  &  & \exists x\lnot Px                                  &  & p\lor q \arrow[rr, no head, dotted] \arrow[rruu, no head]             &  & \lnot (p\land q)          &  & \diamond p \arrow[rr, no head, dotted]                                 &  & \diamond\lnot p                                
\end{tikzcd}
\end{center}
Where in the modal square $\square$ may be the necessity operator, and $\diamond$ may be the possibility operator, but it could also apply to various frameworks for which there are two modal operators with the axiom $\square p\rightarrow \diamond p$.\newline\par
In general there are two abstract forms that correspond to unique ways of constructing the square\footnote{See \cite{moretti} chapter 4.4.2 - however it is easy to verify that contradiction alone does not determine a square, and that if negation is involutive up to semantic equivalence, a square starting from subcontrariety yields an equivalent square to contrariety.}. Given a logical system and two sentences\footnote{Meaning two well-formed syntactical elements that can be evaluated by a model. In the institutional framework they are the elements of $Sen(\Sigma)$.} $\phi,\psi$, having them either in subalternation, or in contrariety/opposition yields (each time) a unique square:\par
\begin{tikzcd}
\phi \arrow[rr, no head, dashed] \arrow[dd] \arrow[rrdd, no head] &  & \lnot\psi \arrow[dd] &  & \phi \arrow[rr, no head, dashed] \arrow[dd] \arrow[rrdd, no head] &  & \psi \arrow[dd] \arrow[lldd, no head] \\
                                                                  &  &                      &  &                                                                   &  &                                       \\
\psi \arrow[rr, no head, dotted] \arrow[rruu, no head]            &  & \lnot\phi            &  & \lnot\psi \arrow[rr, no head, dotted]                             &  & \lnot\phi                            
\end{tikzcd}\par
The first constructed from $\phi,\psi$ being a subalternate/superalternate pair, the second by $\phi,\psi$ being in opposition.
One of the advantages of the institution-theoretic framework is the ability to study those abstract forms not being bound by the intricacies of a particular, concrete logical system. Later in this paper we will study those squares.\newline\par
The Sesmat-Blanche Hexagon of opposition, as an extension of the traditional square, and for modal logic:\newline
\begin{tikzcd}
                                                                                                        & {U \,(:= A\lor E)} \arrow[dddd, no head] &                                                       &  &  &                                                                                                                 & \square p\lor\square\lnot p \arrow[dddd, no head]                               &                                              \\
A \arrow[ru] \arrow[dd] \arrow[rrdd, no head] \arrow[rr, no head, dashed] \arrow[rddd, no head, dashed] &                                          & E \arrow[lu] \arrow[dd] \arrow[lddd, no head, dashed] &  &  & \square p \arrow[dd] \arrow[ru] \arrow[rrdd, no head] \arrow[rr, no head, dashed] \arrow[rddd, no head, dashed] &                                                                                   & \square\lnot p \arrow[dd] \arrow[lu]        \\
                                                                                                        &                                          &                                                       &  &  &                                                                                                                 &                                                                                   &                                              \\
I \arrow[rruu, no head] \arrow[rr, no head, dotted] \arrow[ruuu, no head, dotted]                       &                                          & O \arrow[luuu, no head, dotted]                       &  &  & \diamond p \arrow[rruu, no head] \arrow[rr, no head, dotted] \arrow[ruuu, no head, dotted]                      &                                                                                   & \diamond\lnot p \arrow[luuu, no head, dotted] \\
                                                                                                        & {Y \,(:=I\land O)} \arrow[lu] \arrow[ru] &                                                       &  &  &                                                                                                                 & \diamond p\land\diamond\lnot p \arrow[lu] \arrow[ru] \arrow[ruuu, no head, dashed] &                                             
\end{tikzcd}

\subsection{Prerequisites from Institutions}

We will now present some rudimentary definitions from institution-independent model theory, which we will need later on, along with some examples. For general reference, covering all of the following notions, see~\cite{diaconescubook}.

\begin{definition}
    An \emph{institution} $\mathcal{I}$ is defined as $\mathcal{I}=(Sig^\mathcal{I},Sen^\mathcal{I}, Mod^\mathcal{I},\models^\mathcal{I}$) and consists of:
    \begin{itemize}
        \item A category $Sig^\mathcal{I}$ whose objects are called signatures (usually denoted $\Sigma$) and its arrows signature morphisms.
        \item A functor $Sen^\mathcal{I}:Sig^\mathcal{I}\rightarrow Set$ that maps each signature to a set of \emph{sentences} over that signature (usually denoted $Sen^\mathcal{I}(\Sigma)$).
        \item A functor $Mod^\mathcal{I}:(Sig^\mathcal{I})^{op}\rightarrow Cat$ that maps each signature to a category $Mod(\Sigma)$ whose objects are called $\Sigma-$models and its arrows $\Sigma-$model homomorphisms.
        \item For each $\Sigma$, a relation $\models_\Sigma^\mathcal{I}\subseteq |Mod^\mathcal{I}(\Sigma)|\times Sen^\mathcal{I}(\Sigma)$ called \emph{satisfaction relation}.
    \end{itemize}
    And for each signature morphism $\phi:\Sigma\rightarrow \Sigma'$ the \emph{satisfaction condition} must hold for each $Mod^\mathcal{I}(\Sigma')-$model $M'$ and $Sen^\mathcal{I}(\Sigma)-$sentence $e$:
    \begin{equation*}
        M'\models_{\Sigma'}^\mathcal{I}Sen^{\mathcal{I}}(\phi)(e)\quad iff \quad Mod^\mathcal{I}(\phi)(M')\models_\Sigma^\mathcal{I} e
    \end{equation*}
    \newline
    The satisfaction condition is equivalent to the commutativity of the following diagram:\newline
    \begin{tikzcd}
\Sigma \arrow[dd, "\phi"'] &  & Mod^\mathcal{I}(\Sigma)                                      & \models^\mathcal{I}_\Sigma    & Sen^\mathcal{I}(\Sigma) \arrow[dd, "Sen^\mathcal{I}(\phi)"] \\
                           &  &                                                              &                               &                                                             \\
\Sigma'                    &  & Mod^\mathcal{I}(\Sigma') \arrow[uu, "Mod^\mathcal{I}(\phi)"] & \models^\mathcal{I}_{\Sigma'} & Sen^\mathcal{I}(\Sigma')                                   
\end{tikzcd}

\end{definition}

The satisfaction condition corresponds to the "meta-axiom" of institution-independent model theory, which is \emph{"truth is invariant under change of notation"}. We will drop the $\mathcal{I}$ notation, when it is clear for which institution we are referring to, and similarly $\models_\Sigma$ will be written as $\models$ when no confusion occurs.\par

\begin{example}
    (Many-sorted) First-Order Logic with equations ($\bold{FOL}$). Its signature is a tuple $(S,F,P)$ where $S$ is a set of sort symbols, $F$ is a family of sets of $S-$sorted operation symbols and $P$ is a family of sets of $S-$sorted relation symbols. Operation and Relation symbols are sorted by strings of elements of $S$ (called arity), and operation symbols also have a result sort. A signature morphism is a tuple of functions which map each corresponding element in a suitable way.\par
    The sentence functor maps each signature to the set of first order sentences, built inductively over equational and relational atoms, with iterations of the boolean connectives and quantifiers. It maps each signature morphism to the corresponding "renaming" of sorts, operation symbols and relational symbols in each sentence of the corresponding set.\par
    A $\Sigma-$model $M$ interprets each sort symbol $s$ as a set $M_s$, called the "carrier set of s", each operation symbol as a function between the corresponding carrier sets of the argument sort and the resulting sort of the operation symbol, and each relation symbol as a subset of the set-theoretic product of the carrier sorts of the relation symbol's argument sorts. For a signature morphism $\sigma$, the model reduct of $M'$, denoted $M'|\sigma$ is defined for every sort $s$ as $(M'|\sigma)_s=M'_{\sigma(s)}$. The satisfaction relation is defined inductively on the structure of sentences as the usual Tarskian satisfaction.\par
    If $S$ has only one element we have the single-sorted first-order logic $\bold{FOL^1}$, where arities are numbers instead of sort symbols. The institution of the Propositional Logic $\bold{PL}$ can be recovered from $\bold{FOL}$ by $S=\emptyset$.
\end{example}
\begin{example}
    Propositional Logic ($\bold{PL}$)\cite{kiouvrekis}. A PL-signature is a set of propositional variables. The signature morphisms are the functions between them. $Sen$ maps each set of propositional variables $\Sigma$ to the set of propositional formulas with propositional variables from $\Sigma$ and connectives $\{\land,\lor,\lnot\rightarrow\}$. It maps a signature morphism to its extension for all formulas. $\Sigma-$Models are mappings from $\Sigma$ to $\{0,1\}$, and a morphism between two $\Sigma-$Models $M,M'$ exists iff for all $p\in\Sigma$ it holds that $M(p)\leq M'(p)$. Given a signature morphism $\sigma:\Sigma\rightarrow\Sigma'$ and a $\Sigma'-$model $M'$, its model reduct under $\sigma$ is $M'|\sigma=M'\circ\sigma$. The satisfaction relation is defined as $M\models^{PL}_\Sigma\phi$ iff the standard extension of $M$ to all formulas evaluates $\phi$ to 1.
    \end{example}
\begin{example}
    Propositional Modal Logic ($\bold{MPL}$). It has the same signatures as $\bold{PL}$. Its sentences are formed similarly, but are closed under the boolean connectives, and under the unary modal operators $\{\square,\diamond\}$. A (Kripke) $\Sigma-$model is $(I, W, R)$, where $I$ is an index set, $W$ is a family of 'possible worlds': $W=\{W_i\}_{i\in I}$, $W_i:\Sigma\rightarrow\{0,1\}$, and $R\subseteq I\times I$ is called the \emph{accessibility} relation. A model homomorphism $h:(I,W,R)\rightarrow(I',W',R')$ is a function $I\rightarrow I'$, that respects the accessibility relation, and that $W_i(p)\leq W_{h(i)}'(p)$ for every propositional variable $p\in\Sigma$. Satisfaction $(I,W,R)\models \phi$ is defined as $(I,W,R)\models^i \phi$ for each $i\in I$, and in turn $(I,W,R)\models^i \phi$ iff $W_i(\phi)=1$, for $\phi\in\Sigma$, else by induction on the construction of $\phi$ (Tarskian satisfaction for boolean connectives, $(I,W,R)\models^i \square\phi$ iff $(I,W,R)\models^j \phi$ for each $j$ accessible from $i$, and $\diamond\phi$ being equivalent to $\lnot\square\lnot\phi$).
\end{example}

One important notion is that the satisfaction relation connecting syntax and semantics yields a \emph{Galois Connection} between them. This comprises of two functions, both denoted $*$, one from sets of $\Sigma-$sentences to classes of $\Sigma-$models, and one in the reverse direction. The compositions of these functions can also be shown to be closure operations.

\begin{definition}\footnote{In order to define those operations one has to assume a suitable convention (for example a suitable Grothendieck universe).}
    We can define two \emph{Galois maps}, both symbolized as $*$. 
    \begin{itemize} 
    \item $*:\mathcal{P}(Sen(\Sigma))\rightarrow \mathcal{P}(|Mod(\Sigma)|)$ and is defined as $E^*=\{M\in |Mod(\Sigma)|\; M\models_\Sigma e \text{ for each } e\in E\}$ 
    \item $*:\mathcal{P}(|Mod(\Sigma)|)\rightarrow \mathcal{P}(Sen(\Sigma))$ and is defined as $[M]^*=\{e\in Sen(\Sigma)|\; M\models_\Sigma e \text{ for each } M\in [M]\} $
    \end{itemize}
    Those two functions are proven to form a \emph{Galois Connection}. In this context this means they satisfy the following properties, for any $E,E'\subseteq Sen(\Sigma)$ and $[M],[M']\subseteq |Mod(\Sigma)|$:
    \begin{itemize}
    \item $E\subseteq E'$ implies $E'^*\subseteq E^*$ and $[M]\subseteq [M]'$ implies $[M]'^*\subseteq [M]^*$.
    \item $E\subseteq E^{**}$ and $[M]\subseteq [M]^{**}$
    \end{itemize}
\end{definition}
Where multiple $*$ denote the alternating application of both, and $**$ (either $\mathcal{P}(Sen(\Sigma))\rightarrow \mathcal{P}(Sen(\Sigma))$ or $\mathcal{P}(|Mod(\Sigma)|)\rightarrow \mathcal{P}(|Mod(\Sigma)|)$) are closure operations. It is common to write $\phi^*$ instead of $\{\phi\}^*$.

The Galois maps and the closure operations also have the property:
\begin{itemize}
    \item $E^*= E^{***}$, and $[M]^*= [M]^{***}$
\end{itemize}

If a $\Sigma-$sentence $e$ is satisfied by every $\Sigma-$model, we use the notation $\models_\Sigma e$, while $\not\models_\Sigma e$ denotes the existence of a $\Sigma-$model not satisfying $e$. $M\not\models_\Sigma e$ denotes $M$ not satisfying $e$.

\textbf{Important Note (Hypotheses and Scope).} The logical systems that the full results of this paper apply have classical semantic negation, i.e their semantic negation follows the Law of Excluded Middle and Non-Contradiction in respect to the satisfaction relation: $M\not\models \phi$ if and only if $M\models \lnot \phi$. Also $\lnot,\rightarrow,\lor,\land$ construct sentences the usual way, with the classical Tarskian semantics for all of them. However, when abstracting to the \emph{Dual relations/geometries of opposition}, there are no prerequisites other than institutional and set-theoretic axioms\footnote{The relation between the syntactical (Regular) and Dual relations still requires the extra conditions.} and therefore the "Dual" results are more general. We elect not to study paraconsistent/paracomplete logics at all for methodological reasons\footnote{In those cases we could be asking "what is a contradiction" see for example~\cite{beziau2025} or the way that relations are sometimes fuzzified to \emph{degrees} in many-valued settings.}.

Of the previous examples both $FOL$ and $PL$, expectedly, fall under the full extent of our assumptions. $MPL$, as defined in the example above (also called \emph{global} variant in~\cite{diaconescubook}) has classical semantics at each accessible world, but the universal quantification over possible worlds in satisfaction, without extra assumptions leads to a violation of our assumption on the classical behaviour of semantic negation, and therefore only our Dual results apply. The \emph{local} variant $MPL^\sharp$, whose models are \emph{pointed} over a designated world, and whose satisfaction evaluates to satisfaction in that world (see~\cite{diaconescubook}), fulfills all our assumptions.

\section{Opposition and Implication Geometries in Institutions}

The foundations for describing the Square of Opposition and the Aristotelian Relations in the framework of institution theory have been laid down in \cite{kiouvrekis}. The first step has been translating model theoretic definitions of Contradiction, Contrariety, Sub-Contrariety, and Subalternation in institutional terms, as follows:
\begin{definition}
    Given an institution $\mathcal{I}$ and a signature $\Sigma$, two $\Sigma-$sentences $\phi,\psi$ are:
    \begin{itemize}
        \item In $(\Sigma-)$Contradiction iff $\models_\Sigma \lnot(\phi\land\psi)$ and $\models_\Sigma \lnot(\lnot\phi\land\lnot\psi)$.
        \item In $(\Sigma-)$Contrariety iff $\models_\Sigma\lnot(\phi\land\psi)$ and $\not\models_\Sigma \lnot(\lnot\phi\land\lnot\psi)$.
        \item In $(\Sigma-)$Sub-Contrariety iff $\not\models_\Sigma\lnot(\phi\land\psi)$ and $\models_\Sigma\lnot(\lnot\phi\land\lnot\psi)$.
        \item In $(\Sigma-)$Subalternation iff $\models_\Sigma \phi\rightarrow\psi$ and $\not\models_\Sigma \psi\rightarrow\phi$.
    \end{itemize}
\end{definition}

We note for clarification, that the Subalternation relation is \emph{directed}, i.e when we say that $\phi,\psi$ are in subalternation it is the same to say that $\phi$ is the superaltern, $\psi$ is the subaltern, or that $\phi$ is \emph{superalternate} to $\psi$ and $\psi$ is \emph{subalternate} to $\phi$. The reverse will hold when we later define the Superalternation relation.

Furthermore, if the institution has the usual (Tarskian) semantics, through the Galois Connection between syntax and semantics, those have been translated into set-theoretic relations between models as such:

\begin{definition}\footnote{Whenever we capitalize \emph{Dual} we will be referring to the Dual relations as defined in~\cite{kiouvrekis}, and the duality referred to is the one originating in the syntax-semantics Galois connection. Whenever \emph{dual} is not capitalized, it refers to other notions of duality, either mathematical or philosophical.}
    Given an institution $\mathcal{I}$ and a signature $\Sigma$, two $\Sigma-$sentences:
\begin{itemize}
    \item $\phi^*, \psi^*$ are in (Dual) Contradiction iff $(\phi^*)^c=\psi^*$.
    \item $\phi^*, \psi^*$ are in (Dual) Contrariety iff $(\phi^*)^c\cup(\psi^*)^c= |Mod(\Sigma)|$ and $(\phi^*)^c\cap(\psi^*)^c\neq \emptyset$.
    \item $\phi^*, \psi^*$ are in (Dual) Sub-Contrariety iff $\phi^*\cup\psi^*= |Mod(\Sigma)|$ and $\phi^*\cap\psi^*\neq \emptyset$.
    \item $\phi^*, \psi^*$ are in (Dual) Subalternation iff $\phi^*\subsetneq \psi^*$.
\end{itemize}
\end{definition}

The first expansion of this framework is derived by the work of Smessaert and Demey in \cite{smessaert}, who have noted a combinatorial asymmetry of the Aristotelian relations. More specifically that those relations "fail to provide a full organization of the logical space" as they are neither "mutually exclusive", nor "exhaustive". For example if (with $|Mod(\Sigma)|\neq\emptyset$) there is no model that $\Sigma-$satisfies $\phi$ and it holds that $\models_\Sigma\psi$, then $\phi,\psi$ are contradictory \emph{and} $\phi$ is a superaltern of $\psi$. Also if there are $\Sigma-$models $M,M'$, such that $M\models_\Sigma\phi$ and $M'\not\models_\Sigma\phi$, then $\phi,\lnot\lnot\phi$ are in none of those relations.\par
They attribute this to the underlying "conceptual confusion" as three of them are characterized by the possibility of "the related formulas possibly being true/false together" while one being "characterized by truth propagation" \cite{smessaert}. The semantics of $\phi,\psi$ being in contradiction, contrariety and subcontrariety are, correspondingly that $\phi,\psi$ "cannot be true at the same time\footnote{Here "at the same time" is a descriptive form that is model-theoretically formalized as "in the same world" or "in the same model". We imply no temporal formalization.}, cannot be false at the same time", "cannot be true at the same time, but can be false at the same time", and "cannot be false at the same time, but can be true at the same time". Combinatorially one should expect the existence of a fourth relation corresponding to the semantics of $\phi,\psi$ "can be true at the same time, and can be false at the same time". Similarly the semantics of subalternation, "when $\phi$ is true, $\psi$ is also true (but $\psi$ can be true without $\phi$ being so)" implies the existence of three other statements regarding truth propagation.\par
Smessaert \& Demey \cite{smessaert}, propose a relation of \emph{Non-Contradiction}, which together with Contradiction, Contrariety, and Sub-Contrariety form the \emph{Opposition Geometry}, and relations of \emph{Superalternation, Non-Implication,} and \emph{Bi-Implication} that, together with Subalternation form the \emph{Implication Geometry}. As for semantics, superalternation has the reverse semantics of subalternation; $\phi,\psi$ being in bi-implication means "if either $\phi$ or $\psi$ is true then the other is also true" and $\phi,\psi$ being in non-implication means "any one of $\phi,\psi$ can be true without the other being so".\newline\par
We transfer those relations in the institutional framework:
\begin{definition}
    Given an institution $\mathcal{I}$ and a signature $\Sigma$, two $\Sigma-$sentences $\phi,\psi$ are:
    \begin{itemize}
        \item In $(\Sigma-)$Non-Contradiction iff $\not\models_\Sigma \lnot(\phi\land\psi)$ and $\not\models_\Sigma \lnot(\lnot\phi \land \lnot\psi)$
        \item In $(\Sigma-)$Bi-Implication iff $\models_\Sigma (\phi\rightarrow\psi)$ and $\models_\Sigma (\psi\rightarrow\phi)$
        \item In $(\Sigma-)$Non-implication iff $\not\models_\Sigma (\phi\rightarrow\psi)$ and $\not\models_\Sigma (\psi\rightarrow\phi)$
        \item In $(\Sigma-)$Superalternation iff  $\not\models_\Sigma (\phi\rightarrow\psi)$ and $\models_\Sigma (\psi\rightarrow\phi)$
    \end{itemize}
\end{definition}

Now in the fashion of \cite{kiouvrekis}, we will translate those relations through the Galois Connection to end up with model theoretic relations.

For $\not\models_\Sigma\lnot(\phi\land\psi)$:
\begin{align*}
    \exists M\in |Mod(\Sigma)|: M\models_\Sigma\lnot\lnot(\phi\land\psi)\\
     \Rightarrow \exists M\in |Mod(\Sigma)|: M\models_\Sigma(\phi\land\psi)\\
      \Rightarrow \exists M\in |Mod(\Sigma)|: M\models_\Sigma\phi\quad \text{and}\quad M\models_\Sigma\psi\\
      \Rightarrow \exists M\in |Mod(\Sigma)|: M\in\phi^* \quad \text{and}\quad M\in\psi^* \\
      \Rightarrow \exists M\in |Mod(\Sigma)|: M\in\phi^*\cap\psi^*\\
      \Rightarrow \phi^*\cap\psi^*\neq\emptyset
\end{align*}
For $\not\models_\Sigma\lnot(\lnot\phi\land\lnot\psi)
$:
\begin{align*}
     \exists M\in |Mod(\Sigma)|: M\models_\Sigma\lnot\lnot(\lnot\phi\land\lnot\psi)\\
     \Rightarrow \exists M\in |Mod(\Sigma)|: M\models_\Sigma(\lnot\phi\land\lnot\psi)\\
      \Rightarrow \exists M\in |Mod(\Sigma)|: M\models_\Sigma\lnot\phi\quad \text{and}\quad M\models_\Sigma\lnot\psi\\
      \Rightarrow \exists M\in |Mod(\Sigma)|: M\in(\phi^*)^c \quad \text{and}\quad M\in(\psi^*)^c \\
      \Rightarrow \exists M\in |Mod(\Sigma)|: M\in(\phi^*)^c\cap(\psi^*)^c = (\phi^*\cup\psi^*)^c\\
      \Rightarrow \phi^*\cup\psi^*\subsetneq|Mod(\Sigma)|
      \end{align*}

For $\models_\Sigma\phi\rightarrow\psi$:
\begin{align*}
     \forall M\in|Mod(\Sigma)|: 
     M\models_\Sigma\phi\rightarrow\psi\\
     \Rightarrow \forall M\in|Mod(\Sigma)|:
     M\models_\Sigma\psi\quad whenever\quad M\models_\Sigma\phi\\
     \Rightarrow \forall M\in|Mod(\Sigma)|:
     M\in\psi^*\quad whenever\quad M\in\phi^*\\
     \Rightarrow \phi^*\subseteq\psi^*
      \end{align*}
Similarly $\models_\Sigma\psi\rightarrow\phi$ implies $\psi^*\subseteq\phi^*$      

For $\not\models_\Sigma\phi\rightarrow\psi$:
\begin{align*}
     \exists M\in|Mod(\Sigma)|: 
     M\models_\Sigma\phi\quad and\quad M\not\models_\Sigma\psi\\
     \Rightarrow \exists M\in|Mod(\Sigma)|:
     M\in\phi^*\setminus\psi^*\\
     \Rightarrow \phi^*\not\subseteq\psi^*
      \end{align*}
Similarly $\not\models_\Sigma\psi\rightarrow\phi$ implies $\psi^*\not\subseteq\phi^*$      

\begin{definition}
  Given an institution $\mathcal{I}$ and a signature $\Sigma$, two $\Sigma-$sentences:
\begin{itemize}
    \item $\phi^*, \psi^*$ are in (Dual) Non-Contradiction iff $\phi^*\cup\psi^*\neq|Mod(\Sigma)|$ and $(\phi^*)^c\cup(\psi^*)^c\neq|Mod(\Sigma)|$.
    \item $\phi^*, \psi^*$ are in (Dual) Bi-Implication iff $\phi^*=\psi^*$ .
    \item $\phi^*, \psi^*$ are in (Dual) Non-Implication iff $\phi^*\setminus\psi^*\neq\emptyset$ and 
    $\psi^*\setminus\phi^*\neq\emptyset$.
    \item $\phi^*, \psi^*$ are in (Dual) Superalternation\footnote{Note the notational difference between $\subsetneq$ which implies a \emph{proper subset} and $\not\subseteq$ which implies \emph{"not a subset"}.} iff $\psi^*\subsetneq\phi^*$.
\end{itemize}  
\end{definition}
Taking into consideration the procedure to define the (Dual) Non-Contradiction, Bi-Implication, Non-implication, Superalternation in this work, and the similar procedure in \cite{kiouvrekis} for the traditional Aristotelian Relations, it follows that:
\begin{proposition}
    For any Opposition Relation $R(\phi,\psi)$, applying the $*$ operator results in the corresponding Dual Opposition Relation denoted as $R_*(\phi^*,\psi^*)$.
\end{proposition}

Considering all of the above, it follows that the Dual relations of Opposition and Implication are both \emph{exclusive} and \emph{exhaustive}. For two sentences $\phi,\psi$, the model sets $\phi^*,\psi^*$ belong in exactly one Dual opposition and one Dual implication relation. The Dual opposition relations correspond to the combinatorial closure of possible states for the pair of set-theoretic statements $\phi^*\cup\psi^*= |Mod(\Sigma)|$ and $\phi^*\cap\psi^*=\emptyset$. The Dual implication relations correspond to the combinatorial closure of possible states for the pair of set-theoretic statements $\phi^*\subseteq\psi^*$ and $\psi^*\subseteq\phi^*$. This is the set-theoretic analogue to a remark in \cite{smessaert} on the relations being exclusive and exhaustive for "possible formulas".
\newline\par
Finally, we make some remarks that are trivial but useful, on the relations a sentence $\phi$ is to itself, and how are tautologies and antilogies handled:

Let $|Mod(\Sigma)|\neq\emptyset$:
\begin{enumerate}
    \item If $\phi$ is a $\Sigma-tautology$, then it is in \emph{subcontrariety} to itself, as for all models it is true (triv. together with itself) and there is no model for which it is false (triv. together with itself).
    \item If $\phi$ is a $\Sigma-antilogy$, then it is in \emph{contrariety} to itself, as for all models it is false (triv. together with itself) and there is no model for which it is true (triv. together with itself).
    \item If $\phi$ is a $\Sigma-contingency$ (i.e it has different truth values for different $\Sigma-$models), then it is in \emph{non-contradiction} with itself, as there are models for which it is true (triv. together with itself) and others for which it is false (triv. together with itself).
    \item All sentences are in bi-implication with themselves.
     \item If $\phi$ is a $\Sigma-antilogy$ and $\psi$ a $\Sigma-tautology$, then $\phi$ is a superaltern of $\psi$, and they are also contradictories.
    \item It is trivial by the satisfaction condition and the totality of $Mod(\sigma)(\_)$ that $\Sigma-tautologies$ are mapped to $\Sigma'-tautologies$, $\Sigma-antilogies$ are mapped to $\Sigma'-antilogies$. The reverse is not true in general. It holds if $Mod(\sigma)$ on objects is surjective. As for $\Sigma-contingencies$, it depends on which $\Sigma-$models are $Mod(\sigma)-$images.
\end{enumerate}

Having said the above, we can draw conclusions on the set-theoretic \emph{states} of pairs of model sets. In \cite{smessaert} it has been shown, that given a pair $\phi,\psi$ where neither sentence is a tautology or antilogy, there are seven possible \emph{states}, defined as a pair of an opposition relation with an implication relation. Those are:
\begin{enumerate}
    \item Contradiction, Non-Implication
    \item Contrariety, Non-Implication
    \item Sub-Contrariety, Non-Implication
    \item Non-Contradiction, Bi-Implication
    \item Non-Contradiction, Subalternation
    \item Non-Contradiction, Superalternation
    \item Non-Contradiction, Non-Implication
\end{enumerate}
It can be easily verified that those are also the possible set-theoretic states defined by Dual Relations, if neither sentence is a tautology or an antilogy. The pair of Dual Contradiction with Dual Bi-Implication is set-theoretically impossible for any non-empty model universe, while the rest of the pairs of Dual relations correspond to the following:
\begin{enumerate}
    \item Dual Contrariety, Dual Subalternation/Superalternation correspond to one of the sentences being a $\Sigma-$antilogy (thus its model set being $\emptyset$) and the other being a $\Sigma-$contingency.
    \item Dual Contradiction, Dual Subalternation/Superalternation correspond to one of the sentences being a $\Sigma-$antilogy and the other being a $\Sigma-$tautology (thus the model sets being $\emptyset,|Mod(\Sigma)|$).
    \item Dual Contrariety, Dual Bi-Implication corresponds to both sentences being $\Sigma-$antilogies (i.e the model sets being both $\emptyset$).
    \item Dual Subcontrariety, Dual Bi-Implication corresponds to both sentences being $\Sigma-$tautologies (i.e the model sets being both $|Mod(\Sigma)|$).
    \item Dual Subcontrariety, Dual Subalternation/Superalternation correspond to one of the sentences being a $\Sigma-$tautology (thus its model set being $|Mod(\Sigma)|$) and the other being a $\Sigma-$contingency.
    
\end{enumerate}
Considering the above, one can verify that the pairs of Dual relations correspond exactly to the (combinatorial) closure of the states of two sets, i.e to all the possible situations two sets can exist, considering a) if their intersection is non-empty, b) if their union takes up all the $|Mod(\Sigma)|$, c) if a set is a subset of another, d) if a set is a superset of another, and e) taking into account one or both the sets being either $\emptyset$ or $|Mod(\Sigma)|$. Those states\footnote{Those are strictly speaking \emph{possible} states: Their existence is dependent on the existence of enough models, and on model classes being defined as $E^*$ for some set of sentences, which is dependent itself on the specific institution, signature, etc.} are 15, while the 16th state that is produced combinatorially is the state where everything is empty (which corresponds to non-existence of models in $|Mod(\Sigma)|$ and to $\phi^*,\psi^*$ being in Dual Bi-Implication and Contradiction). In all other states discussed previously, it holds that $|Mod(\Sigma)|\neq\emptyset$. \newline\par

\section{Preservation through Change of Notation}
Transferring notions from opposition theory in a novel framework, would have little interest, if that framework does not offer novel approaches, that could bear novel results. For institution theory, one of those features is the abstract treatment of syntactical objects (sentences) that enables us to formally treat the abstract squares. Another is the ability to translate the square into classes of models.\par
One of the most important features of Institution Theory is its ability to uniformly treat changes in notation (i.e signature morphisms), and the corresponding syntax and model homomorphisms. Usually when some object or property is uttered in the institutional "language", it is common to try to utilize this feature and inquire as to whether it is preserved under translation. In \cite{kiouvrekis} the authors explain that the abstract square (the one constructed by Contrariety of $\phi,\psi$) either is preserved, or collapses to a contradictory line, when for example both $\phi,\psi$ are translated to the same sentence of a new signature. We will attempt to deepen this inquiry, to understand when and why each happens. Furthermore we will consider more general conditions than the ones implicitly or explicitly considered in \cite{kiouvrekis}, and expand the typology of possible results of the mapping of the square through change of notation: specifically, \emph{we encounter two more possible outcomes for the mapping of the square other than preservation or collapse}.
\smallbreak

For most logical systems, given two sentences\footnote{By "sentences" here we mean the well-formed syntactic unit.} $\phi,\psi$, then $\lnot(\phi\land\psi)$, $\lnot(\lnot\phi\land\lnot\psi)$, $\phi\rightarrow\psi$, $\psi\rightarrow\phi$ are also sentences, by the inductive construction of its syntax containing boolean connectives. Thus in those cases, we use the meta-axiom of institutions to translate the square through a change of notation.

\begin{proposition}
    In any institution whose syntax is closed under boolean connectives, the satisfaction of the expressions defining the Aristotelian relations is preserved through signature morphisms.
\end{proposition}

\begin{proof}
    Let $e$ be any of the expressions defining the Aristotelian relations, defined on a signature $\Sigma$. As the institution's syntax is inductively closed under boolean connectives, $e$ is a $\Sigma-$sentence. Therefore, it is subject to the Satisfaction Condition.\par
    Let a signature morphism $\sigma:\Sigma\rightarrow\Sigma'$ and a $\Sigma'-$model $M'$, then the satisfaction condition is
    \begin{equation*}
        M'\models_{\Sigma'}Sen(\sigma)(e)\quad iff \quad Mod(\sigma)(M')\models_\Sigma e
    \end{equation*}
    $Mod(\sigma)$ is a total mapping, thus every $M'\in |Mod(\Sigma')|$ is mapped through it. Because the satisfaction condition holds for every $M'$, whenever $\models_\Sigma e$, then also $\models_{\Sigma'}Sen(\sigma)(e)$\footnote{The same can be shown to hold for $\not\models$ if at least one model $M\not\models e$ is a model reduct of some model in $|Mod(\Sigma')|$.}. Finally, by Satisfaction Condition and the classic Tarskian semantics assumed for usual Boolean connectives, it holds that $Sen$ respects boolean connectives up to semantic equivalence\footnote{\cite{diaconescubook} Chapter 5}\footnote{There is a detail to be discussed here, as boolean connectives in institution theory are preserved up to semantic equivalence. However, as noted before, the conditions of usual semantics for connectives may be dropped if working on Dual Opposition Relations, as we will see in the next section. Dual Relations do not rely on the Institutions having boolean connectives. Only their construction through the syntactic expression does so.}. For example $Sen(\sigma)(\lnot(\phi\land\psi))\equiv\lnot(Sen(\sigma)(\phi\land\psi))\equiv\lnot (Sen(\sigma)(\phi)\land Sen(\sigma)(\psi))$.
\end{proof}
One must be careful about what is actually proven here: that the satisfaction of the expression is preserved - not that the translated expression is an Aristotelian expression in the new sentence set, and not that the relations themselves are translated. The conditions of the relations themselves may be affected by models not in the image of $Mod(\sigma)$. For example, for the existential conditions of any Aristotelian relation\footnote{i.e "There exists a Model such that both sentences are ..."} it is not a given that any $\Sigma-$model satisfying those conditions will be in the image of $Mod(\sigma)$.

Thus, under any condition that renders that irrelevant, we have the preservation of Opposition and Implication relations posited in \cite{kiouvrekis} as a direct corollary:
\begin{corollary}
    Let $\sigma:\Sigma\rightarrow\Sigma'$ be a signature morphism. If two $\Sigma-$sentences $\phi,\psi$ are in an Aristotelian Relation $R$ in\footnote{This condition could also be an even stronger condition on $Mod(\sigma)$ itself, such as the object function of $Mod(\sigma)$ being surjective - with the benefit of not restricting $|Mod(\Sigma)|$ to the image of $|Mod(\Sigma')|$.} $Mod(\sigma)(|Mod(\Sigma')|)$, then $Sen(\sigma)(\phi), Sen(\sigma)(\psi)$, if they are distinguishable, are also in relationship $R$. Symbolically $R_{|Mod(\sigma)}(\phi,\psi)$ implies $R(Sen(\sigma)(\phi),Sen(\sigma)(\psi))$.
\end{corollary}

The result implied here is that \emph{the satisfaction condition preserves the opposition and implication relations in most cases} (i.e distinguishability). Any non-preservation is due to \emph{the relation being defined by models not in the translation}. If we abandon the implicit condition of \cite{kiouvrekis}, which is that the $\Sigma-$models not in the $Mod(\sigma)-$image of $|Mod(\Sigma')|$ do not matter (whichever condition we encode this in the corollary), we end up with a more interesting situation, and the preservation is not generally implied. In order to inquire on that we consider the expressions defining the Aristotelian relations again:
\begin{itemize}
    \item The expressions $\models_\Sigma e$ imply that for every $M\in|Mod(\Sigma)|$, $M\models_\Sigma e$ therefore there is no difference in what happens in the image of $Mod(\sigma)$ and in the rest of $|Mod(\Sigma)|$. Thus Contradiction is always preserved.
    \item The expression $\not\models_\Sigma\lnot(\phi\land\psi)$ implies the existence of a $\Sigma-$model that does not satisfy this expression. If at least one of those models is a $Mod(\sigma)-$image of some $\Sigma'-$model then $\Sigma-$Subcontrariety yields $\Sigma'-$Subcontrariety. If none of those models are in the $Mod(\sigma)-$image, then it holds that $\models_{\Sigma'}\lnot(Sen(\sigma)(\phi)\land Sen(\sigma)(\psi))$ and it yields $\Sigma'-$Contradiction. Similarly for the expression $\not\models_\Sigma\lnot(\lnot\phi\land\lnot\psi)$ and Contrariety. The combination of those possibilities implies that $\Sigma-$Non-Contradiction may yield any of the opposition relations in $\Sigma'$.
    \item Similarly to contradiction, $\Sigma-$Bi-Implication yields only $\Sigma'-$Bi-Implication.
    \item Similarly to the opposition relations other than contradiction, the $\Sigma-$Subalternation and $\Sigma-$Superalternation are either preserved in $\Sigma'$, or yield $\Sigma'-$Bi-Implication depending on the existence of a model that does not satisfy $\psi\rightarrow\phi$ or $\phi\rightarrow\psi$ respectively in $Mod(\sigma)(|Mod(\Sigma')|)$. Their combination implies that $\Sigma-$Non-Implication may yield any of the implication relations in $\Sigma'$.
\end{itemize}

One can immediately note the limitations of a purely syntactical approach, as for those new states one must inquire the existence of models. Those considerations immediately yield a generalized version of the previous Corollary:

\begin{proposition}
Let $\sigma:\Sigma\rightarrow\Sigma'$ be a signature morphism. If two $\Sigma-$sentences $\phi,\psi$ are in an Aristotelian Relation $R$, then $Sen(\sigma)(\phi), Sen(\sigma)(\psi)$, if they are distinguishable, are in an Aristotelian relationship $R'$ as such:\begin{itemize}
    \item If $R$ is $\Sigma-$Contradiction (resp. $\Sigma-$Bi-Implication) then $R'$ is $\Sigma'-$Contradiction (resp. $\Sigma'-$Bi-Implication).
    \item If $R$ is $\Sigma-$Contrariety (resp. $\Sigma-$Subcontrariety) then $R'$ is either $\Sigma'-$Contradiction or $\Sigma'-$Contrariety (resp. either $\Sigma'-$Contradiction or $\Sigma'-$Subcontrariety).
    \item If $R$ is $\Sigma-$Subalternation (resp. $\Sigma-$Superalternation) then $R'$ is either $\Sigma'-$Subalternation or $\Sigma'-$Bi-Implication (resp. either $\Sigma'-$Superalternation or $\Sigma'-$Bi-Implication).
    \item If $R$ is $\Sigma-$Non-Contradiction (resp. $\Sigma-$Non-Implication) then $R'$ is any Opposition Relation in $\Sigma'$ (resp. any Implication Relation in $\Sigma'$).
\end{itemize}

\end{proposition}

\begin{flushleft}
\textbf{Transformations of the Square}
\end{flushleft}

The question that follows is how one mapping of $R$ to $R'$ relates to another (for the same signature morphism), which is similar to the original question of how the square is "translated" to another signature.\par
Let the square be constructed by the $\Sigma-$Contrariety of $\phi,\psi$. If $Sen(\sigma)(\phi)$, $Sen(\sigma)(\psi)$ are in $\Sigma'-$contrariety then it follows\footnote{From an abstract/formal point of view, any contrarian or subalternate relation uniquely define a square \cite{moretti}. In order to prove the construction below one can either prove it in every step of the way, or can just remember that $Sen(\sigma)(\lnot\phi)^*=(\lnot Sen(\sigma)(\phi))^*$} that the square is \emph{preserved}.

\begin{tikzcd}
\phi \arrow[rr, no head, dashed] \arrow[dd] \arrow[rrdd, no head] &  & \psi \arrow[dd] \arrow[lldd, no head] &  & Sen(\sigma)(\phi) \arrow[dd] \arrow[rr, no head, dashed] \arrow[rrdd, no head] &  & Sen(\sigma)(\psi) \arrow[dd] \arrow[lldd, no head] \\
                                                                  &  & {} \arrow[rr, "Sen(\sigma)"]          &  & {}                                                                             &  &                                                    \\
\lnot\psi \arrow[rr, no head, dotted]                             &  & \lnot\phi                             &  & Sen(\sigma)(\lnot\psi) \arrow[rr, no head, dotted]                             &  & Sen(\sigma)(\lnot\phi)                            
\end{tikzcd}

If $Sen(\sigma)(\phi),Sen(\sigma)(\psi)$ are in $\Sigma'-$contradiction, then: the diagonals are also contradictory by preservation of contradiction. $Sen(\sigma)(\lnot\phi),Sen(\sigma)(\lnot\psi)$ are in $\Sigma'-$contradiction as $\lnot(Sen(\sigma)(\lnot\phi)\land Sen(\sigma)(\lnot\psi))\equiv\lnot(\lnot Sen(\sigma)(\phi)\land\lnot Sen(\sigma)(\psi))$ which holds for all $\Sigma'-$models, by the $\Sigma'-$contradiction of $Sen(\sigma)(\phi),Sen(\sigma)(\psi)$. Now let $\not\models_{\Sigma'} Sen(\sigma)(\lnot\psi)\rightarrow Sen(\sigma)(\phi)$, this implies that there exists a $\Sigma'-$model $M'$ that satisfies $Sen(\sigma)(\lnot\psi)$ and does not satisfy $Sen(\sigma)(\phi)$, which (under our general assumptions, like semantic negation following LEM) implies it satisfies $\lnot Sen(\sigma)(\phi)$, which by $\mathcal{I}$ having internal connectives, implies the satisfaction of $Sen(\sigma)(\lnot\phi)$. However by the contradiction of $Sen(\sigma)(\lnot\phi),Sen(\sigma)(\lnot\psi)$ this cannot hold, and therefore $\models_{\Sigma'} Sen(\sigma)(\lnot\psi)\rightarrow Sen(\sigma)(\phi)$. Thus $Sen(\sigma)(\phi)$ and $Sen(\sigma)(\lnot\psi)$ are in $\Sigma'-$Bi-implication. Similarly for $Sen(\sigma)(\lnot\phi)$ and $Sen(\sigma)(\psi)$.

\begin{tikzcd}
\phi \arrow[rr, no head, dashed] \arrow[dd] \arrow[rrdd, no head] &  & \psi \arrow[dd] \arrow[lldd, no head] &  & Sen(\sigma)(\phi) \arrow[dd, shift right] \arrow[rr, no head] \arrow[rrdd, no head] &  & Sen(\sigma)(\psi) \arrow[dd, shift right] \arrow[lldd, no head] \\
                                                                  &  & {} \arrow[rr, "Sen(\sigma)"]          &  & {}                                                                                  &  &                                                                 \\
\lnot\psi \arrow[rr, no head, dotted]                             &  & \lnot\phi                             &  & Sen(\sigma)(\lnot\psi) \arrow[rr, no head] \arrow[uu, shift right]          &  & Sen(\sigma)(\lnot\phi) \arrow[uu, shift right]                 
\end{tikzcd}

Similarly, the square constructed by the $\Sigma-$subalternation of $\phi$ to $\psi$ is \emph{preserved} if and only if the subalternation is preserved through $Sen(\sigma)$. Otherwise, if it is mapped to $\Sigma'-$bi-implication, the square follows (by contraposition) to be:\par
\begin{tikzcd}
\phi \arrow[dd] \arrow[rr, no head, dashed] \arrow[rrdd, no head] &  & \lnot\psi \arrow[dd] \arrow[lldd, no head] &  & Sen(\sigma)(\phi) \arrow[dd, shift right] \arrow[rr, no head] \arrow[rrdd, no head] &  & Sen(\sigma)(\lnot\psi) \arrow[dd, shift right] \arrow[lldd, no head] \\
                                                                  &  & {} \arrow[rr, "Sen(\sigma)"]               &  & {}                                                                                  &  &                                                                      \\
\psi \arrow[rr, no head, dotted]                                  &  & \lnot\phi                                  &  & Sen(\sigma)(\psi) \arrow[uu, shift right] \arrow[rr, no head]                       &  & Sen(\sigma)(\lnot\phi) \arrow[uu, shift right]                      
\end{tikzcd}

From the above it is implied that: \emph{Given distinguishability of the sentence images, the square of opposition is preserved through signature morphisms if and only if the relation producing it in $|Mod(\Sigma)|$ is preserved by its restriction to $Mod(\sigma)(|Mod(\Sigma')|)$.} 

The situation with Contradictions and Bi-Implications seems similar to a "collapse" to a "line of contradiction" (as presented in \cite{kiouvrekis}). However we consider this situation conceptually different. The "line of contradiction" corresponds to two sentences being mapped onto the same sentence, hence the $Sen(\sigma)-$image is trivially in Bi-Implication to \emph{itself}. Here we considered the two images \emph{distinguishable}. We know that boolean negations and equivalences (which trivially correspond to the Dual Contradictions and Bi-Implications) are unique up to \emph{elementary equivalence}, and therefore, the sentences in Bi-Implication can be distinguishable. We consider this situation conceptually different than a "collapse", as it corresponds to the difference between two sentences being equal, and two sentences being satisfied by the same models.

\begin{flushleft}
\textbf{Special Cases - Having the same image}
\end{flushleft}

We will consider, for a moment, the relation of $|Mod(\Sigma)|$ and $Mod(\sigma)(|Mod(\Sigma')|)$ as regular/irrelevant. Then for the square to be preserved under signature morphisms there exist two conditions that are in a sense "hidden".\par
\begin{enumerate}
    \item The satisfaction of the sentence $Sen(\sigma)(e)$ always follows, but it is not guaranteed that it will be a condition of an Aristotelian relation. That is the reason of the distinguishability condition in the corollary (however it is more general than the distinguishability).
    \item There is an ontological premise, that the $\Sigma-$sentences $\phi,\psi$ exist. This hidden condition is discussed in a slightly different framework in \cite{gantzounis} where existential conditions are added to an institution morphism from first order logic to traditional logic.
\end{enumerate}

These conditions delineate the situations in which the square is not preserved, and "collapses".\newline\par

To explain the first condition, we will use an example from \cite{kiouvrekis}, in Propositional Logic $p\land q$ is the superaltern of $p\lor q$. However a $\sigma$ that induces $Sen(\sigma)(p)=Sen(\sigma)(q)$ implies $Sen(\sigma)(p\land q) \equiv Sen(\sigma)(p\lor q)$. By the trivial conditions the $\sigma-$images are in Non-Contradiction and Bi-implication, while the corollary -if it held- would imply they are in subalternation. This example shows that the first condition is wider than distinguishability. Thus, if we want to understand the function of translation on the abstract squares we have to construct an exhaustive typology of these cases. We will inquire on whether there are mappings of two sentences in each opposition and implication relation to the same sentence. At the same time, we will use the exhaustive state-catalogue of opposition/implication combinations to unveil the corresponding (and possible) "translations" of the square under signature morphisms.
\newline

Now we inquire on the cases where the $Sen(\sigma)-$images of the sentences in an Opposition or Implication relation are not distinguishable.
First of all we can never map a $\Sigma-$sentence and its negation to the same $\Sigma'-$sentence (provided, of course, that $|Mod(\Sigma')|\neq\emptyset$). If we could by satisfaction condition there would be $\Sigma-$models (at least those that are $Mod(\sigma)-$images of $\Sigma'-$models) that would satisfy both or not-satisfy both. If we supposed that such sentences existed, and used the first proposition we would get $M'\models_{\Sigma'}\chi$ and $M'\models_{\Sigma'}\lnot\chi$, where $\chi$ would be their $Sen(\sigma)-$image.\par Thus the second condition (of existence) is important. While, having classical negation those two approaches seem identical, in a more abstract setting, the first is stronger than the second. That is because, in paraconsistent logics, $p\land\lnot p$ is not identical to the notion of contradiction, and can have truth values other than 0.\cite{beziau2025}\cite{beziauslater} While we do not treat paraconsistent logics in this work, the difference between those two notions remains valid.\par

Now let $\phi,\psi$ in $\Sigma-$contrariety. If they both map through the induced sentence function of a $\sigma:\Sigma\rightarrow\Sigma'$ to the same $\Sigma'-$sentence $\chi$, then by satisfaction condition they must be satisfied by the same models and not satisfied by the same models. By the definition of contrariety, they cannot be both satisfied by the same model, thus we conclude that all $\Sigma-$models that are $Mod(\sigma)-$images of $Mod(\Sigma')$ models do not satisfy either. This means that, given a $\sigma:\Sigma\rightarrow\Sigma'$, for two contrarian $\Sigma-$sentences to be mapped onto the same $\Sigma'-$sentence, this $\Sigma'-$sentence must never be satisfied in $|Mod(\Sigma')|$, i.e be a $\Sigma'-antilogy$. If this does happen, then the condition $\models_\Sigma\lnot(\phi\land\psi)$ translates exactly to $\models_{\Sigma'}\lnot\chi$. The condition $\not\models_\Sigma\lnot(\lnot\phi\land\lnot\psi)$ does not "translate". By that we do not mean that the
syntactical analogue does not hold: it actually does (for non-empty model collections) as the mapped condition is semantically equivalent to $\not\models_{\Sigma'}\lnot\lnot \chi$. What we mean is that none of the $\Sigma-$models that do satisfy $\lnot(\lnot\phi\land\lnot\psi)$ is in the $Mod(\sigma)-$image of a $Mod(\Sigma')-$model collection (if they were they would satisfy $\chi$), and the ones that do not satisfy this, if they are $Mod(\sigma)-$images of a $Mod(\Sigma')-$model, also by satisfaction condition, satisfy $\lnot\chi$ in $\Sigma'$. In other words, none of the models that distinguish semantically $\phi,\psi$ "survive" (are reducts of $\Sigma'$-models).\newline
\resizebox{1\textwidth}{!}{%
\begin{tikzpicture}
\centering

\tikzstyle{every node}=[font=\normalsize]
\draw  (2.75,11.25) circle (1.25cm);
\draw  (9.5,11.25) circle (2.75cm);
\draw [->, >=Stealth] (2.75,12.5) -- (8,11.75);
\draw [->, >=Stealth] (2.75,10) -- (8.25,10.25);
\node [font=\normalsize] at (5,12.5) {$Mod(\sigma)$};
\node [font=\normalsize] at (0.75,11.25) {$|Mod(\Sigma')|$};
\node [font=\normalsize] at (13,11.75) {$|Mod(\Sigma)|$};
\draw  (8.25,11) circle (0.75cm);
\node [font=\normalsize] at (8,11) {};
\node [font=\normalsize] at (8,11) {$Mod(\sigma)(|Mod(\Sigma')|)$};
\draw [dashed] (7.5,13) .. controls (9.75,12) and (9.75,12.25) .. (11.75,13);
\draw [dashed] (7.5,9.5) .. controls (9.75,10.25) and (9.75,10.25) .. (11.75,9.5);
\node [font=\normalsize] at (9.5,13) {$M\not\models\phi$, $M\models\psi$};
\node [font=\normalsize] at (9.5,9.25) {};
\node [font=\normalsize] at (9.75,9.75) {};
\node [font=\normalsize] at (9.5,9.5) {$M\models\phi$, $M\not\models\psi$};
\node [font=\normalsize] at (3,11) {};
\node [font=\normalsize] at (2.5,11) {
};
\node [font=\normalsize] at (2.5,11.5) {$M'\not\models\chi$};
\node [font=\normalsize] at (10.5,11.5) {$M\not\models\phi$,$M\not\models\psi$};

\label{fig:my_label}
   
\end{tikzpicture}
}
\newline
The corresponding case for $\phi,\psi$ in $\Sigma-$subcontrariety is the "dual". If there exists a signature, such that a subcontrarian pair is mapped to the same sentence $\chi$, then $\chi$ is a $\Sigma'-$tautology and the $\Sigma-$models that are $Mod(\sigma)(\_)-$images satisfy both $\phi,\psi$. Notice that in the abstract square constructed by the contrariety of $\phi,\psi$, its image through $Sen(\sigma)$ maps the contrarian $\phi,\psi$ to an antilogy $\chi$ which is trivially contrarian to itself, and the subcontrarian $\lnot\phi,\lnot\psi$ to a tautology $\lnot\chi$, which is trivially subcontrarian to itself.
\newline
We can therefore study, the behavior of the abstract square constructed by the contrariety of $\phi,\psi$ under change of notation, with the added premise that $\phi,\psi$ are mapped to the same sentence $\chi$. $\chi$ being a $\Sigma'-antilogy$ and $\lnot\chi$ being a $\Sigma'-tautology$ is exactly the case when two sentences can be both contradictory and in subalternation. Thus it can be argued that, even trivially, the square does not collapse, and remains invariant under translation.
\newline
\begin{tikzcd}
\phi \arrow[rr, no head, dashed] \arrow[dd] \arrow[rrdd, no head] &  & \psi \arrow[dd] &                                                           & \chi\quad antilogy &    & \chi \arrow[rr, no head, dashed] \arrow[dd] \arrow[rrdd, no head] &  & \chi \arrow[dd] \\
                                                                  &  &                 & {} \arrow[rr, "Sen(\sigma)(\phi)=\chi=Sen(\sigma)(\psi)"] &                           & {} &                                                                   &  &                 \\
\lnot\psi \arrow[rr, no head, dotted] \arrow[rruu, no head]       &  & \lnot\phi       &                                                           &                           &    & \lnot\chi \arrow[rr, no head, dotted] \arrow[rruu, no head]       &  & \lnot\chi      
\end{tikzcd}
\newline
Let $\phi$ be a $\Sigma-$superaltern of $\psi$, and a $\sigma:\Sigma\rightarrow\Sigma'$. As explained above, if they have the same $Sen(\sigma)-$image, then all the $\Sigma-$models that are images of $\Sigma'-$models either satisfy both $\phi,\psi$, or none. If such a pair exists, the condition $\models_\Sigma\phi\rightarrow\psi$, through the satisfaction condition translates to $\models_{\Sigma'}\chi\rightarrow\chi$ which is equivalent to what we discussed above, and is also a $\Sigma'-$tautology, thus it is trivially subcontrarian to itself. $\chi$ is in bi-implication to itself. However $\models_{\Sigma'}\chi\rightarrow\chi$ implies that all $\Sigma$-models that are $Mod(\sigma)-$images satisfy $\psi\rightarrow\phi$.
\newline
\resizebox{1\textwidth}{!}{%
\begin{tikzpicture}
\centering
\tikzstyle{every node}=[font=\small]
\draw  (4.5,13.5) circle (1.5cm);
\draw  (12.5,13) circle (2.75cm);

\draw  (11.5,13) circle (1cm);
\draw [dashed] (12.25,11.5) -- (12,11.25);
\node [font=\LARGE] at (3.5,14) {};
\node [font=\normalsize] at (3.75,11) {$|Mod(\Sigma')|$};
\node [font=\normalsize] at (4.5,14.5) {$M' \not \models \chi$};

\node [font=\small] at (12.25,11.75) {$Mod(\sigma)(|Mod(\Sigma')|)$};
\draw [->, >=Stealth] (4.5,15) -- (11.25,14);
\draw [->, >=Stealth] (4.5,12) -- (11.25,12);
\node [font=\small] at (7.75,14.75) {Mod($\sigma$)};
\draw [dashed] (3,13.5) -- (6,13.5);
\node [font=\small] at (4,12.5) {$M' \models \chi$};
\node [font=\normalsize] at (12.75,9.75) {$|Mod(\Sigma)|$};
\node [font=\normalsize] at (14.5,13.5) {$M\not\models\phi$};
\node [font=\normalsize] at (14.5,13) {$M\models\psi$};
\draw [dashed] (9.75,13) -- (14,13);
\node [font=\normalsize] at (12.5,15) {$M\not\models\phi$, $M\not\models\psi$};
\node [font=\normalsize] at (12.25,10.75) {$M\models\phi$, $M\models\psi$};
\draw [dashed] (14.5,14.75) .. controls (13.75,13.25) and (13.75,13) .. (14.25,11);

\label{fig:my_label}
\end{tikzpicture}
}

From the above it can be implied that our premise can only exist when $Mod(\Sigma')$ is mapped to the restriction of $Mod(\Sigma)$ such that $\phi,\psi$ are in \emph{Bi-implication}. This is important, as it is a case for which signature morphisms do not respect an aristotelian relation.\par 

As for the square of opposition, if $\chi$ is a $\Sigma'-$contingency, which implies that $\phi,\psi$ are $\Sigma-$contingencies (by sat.cond.), then this is exactly the case where the square collapses to a line, as shown in the previous example: $\chi$ is in bi-implication and non-contradiction with itself, the same with $\lnot\chi$, while $\chi,\lnot\chi$ are in contradiction and non-implication.

\begin{tikzcd}
\phi \arrow[rr, no head, dashed] \arrow[dd] \arrow[rrdd, no head] &  & \lnot\psi \arrow[dd] &                                                           &  &    &                          &  &           \\
                                                                  &  &                      & {} \arrow[rr, "Sen(\sigma)(\phi)=\chi=Sen(\sigma)(\psi)"] &  & {} & \chi \arrow[rr, no head] &  & \lnot\chi \\
\psi \arrow[rr, no head, dotted] \arrow[rruu, no head]            &  & \lnot\phi            &                                                           &  &    &                          &  &          
\end{tikzcd}

However, in the cases that $\chi$ is either a $\Sigma'-tautology$ or a $\Sigma'-antilogy$, then the square is neither preserved, nor collapses, instead it "rotates". This is easy to verify by considering that a) antilogies are in contrariety to themselves, while tautologies in subcontrariety b) antilogies are superalternate to tautologies c) negations of tautologies are antilogies and vice versa.

\begin{tikzcd}
\phi \arrow[rr, no head, dashed] \arrow[dd] \arrow[rrdd, no head] &  & \lnot\psi \arrow[dd] &                                                           & \chi\quad antilogy &    & \chi \arrow[dd, no head, dashed] \arrow[rr] \arrow[rrdd, no head] &  & \lnot\chi \arrow[dd, no head, dotted] \\
                                                                  &  &                      & {} \arrow[rr, "Sen(\sigma)(\phi)=\chi=Sen(\sigma)(\psi)"] &                    & {} &                                                                   &  &                      \\
\psi \arrow[rr, no head, dotted] \arrow[rruu, no head]            &  & \lnot\phi            &                                                           &                    &    & \chi \arrow[rr] \arrow[rruu, no head]                             &  & \lnot\chi           
\end{tikzcd}

\smallbreak
\begin{tikzcd}
\phi \arrow[rr, no head, dashed] \arrow[dd] \arrow[rrdd, no head] &  & \lnot\psi \arrow[dd] &                                                           & \chi\quad tautology &    & \chi \arrow[dd, no head, dashed] \arrow[rrdd, no head] &  & \lnot\chi \arrow[dd, no head, dotted] \arrow[ll] \\
                                                                  &  &                      & {} \arrow[rr, "Sen(\sigma)(\phi)=\chi=Sen(\sigma)(\psi)"] &                     & {} &                                                        &  &                                                  \\
\psi \arrow[rr, no head, dotted] \arrow[rruu, no head]            &  & \lnot\phi            &                                                           &                     &    & \chi \arrow[rruu, no head]                             &  & \lnot\chi \arrow[ll]                            
\end{tikzcd}

This final case is one (trivial as it may be) not yet described in the context of institution theory. \newline

To conclude, in regards to the collapse of the square to a line, we have already explained the condition of the sentences being indistinguishable (and not just equivalent). In the case where we pre-suppose indistinguishability we underline the need for Bi-Implication/Contradiction (which was implied when discussing the condition of distinguishability). In the cases of the $Sen(\sigma)-$image being either a tautology or an antilogy, the existential prerequisite for collapse may be met, but we consider the opposition relations that appear internally to be important enough so that the square cannot be considered to "collapse". However this second case rests on rather a methodological position, rather than a mathematical one, and therefore it could be disregarded.

Thus we can conclude that:\par
\smallbreak
\begin{center}
    A square of opposition in an institution is invariant under change of notation if and only if the subalternate/superalternate pair is mapped to distinguishable \emph{and} semantically non-equivalent sentences.
\end{center}
\smallbreak
Proceeding to the newly imported opposition and implication relations, under a $Sen(\sigma)$ that identifies $\phi,\psi$:\par
\begin{itemize}
    \item \emph{Superalternation} is the same as Subalternation, and thus is not preserved (Strictly speaking, the dual part is "lost" under the signature morphism).
    \item \emph{Non-Contradiction} is preserved if and only if both sentences are mapped to a $\Sigma'-$contingency. If they are mapped to a $\Sigma'-$tautology (which is trivially subcontrarian to itself) this is due to the $Mod(\sigma)-$ image of $Mod(\Sigma')$ being a subset of $\phi^*\cap\psi^*$. If they are mapped to a $\Sigma'-$antilogy (which is trivially contrarian to itself) this is due to the $Mod(\sigma)-$ image of $Mod(\Sigma')$ being a subset of $(\phi^*)^c\cap(\psi^*)^c$.
    \item \emph{Bi-Implication} is preserved.
    \item \emph{Non-implication}, when imaged under a $Sen(\sigma)$ that identifies $\phi,\psi$, is not preserved. Their image $\chi$ is (trivially in Bi-Implication with itself), because any model $M\in(\phi^*\setminus\psi^*)\cup(\psi^*\setminus\phi^*)$ has to not be in the $Mod(\sigma)-$image of $Mod(\Sigma')$ by the satisfaction condition. If $\chi$ is a $\Sigma'-$contingency (corr.antilogy, tautology) it is also in $\Sigma'-$Non-Contradiction, (corr. Contrariety, Subcontrariety) with itself (trivially).
\end{itemize}

Thus we can conclude that, as far as the satisfaction meta-axiom of Institution Theory is concerned (i.e for the models it applies to), it completely respects the concept of "two sentences being (or not) true/false together" (i.e in the same model), but -under certain conditions- fails to respect (the asymmetry of) "truth propagation". These conditions are the existence of an asymmetry in truth propagation, while -at the same time- "forgetting"\footnote{i.e syntactic, and not only semantic identification. The difference between syntactic vs. semantic-only identification is a crucial reason we distinguish the collapse.} the existence of one of the two sentences. This fact reveals a hidden presupposition of the translation itself, which seems to bear some resemblance to the (distinct) problems of ontological non-neutrality of subalternation\footnote{i.e, the existential assumptions of the traditional square of opposition. By ontological neutrality/non-neutrality we refer to objects whose truth is purely logical vs. objects whose truth does not depend only on logic, but the way the world is, for example existence~\cite{gantzounis}. The writers of \cite{gantzounis} rigorously examine which of the existential assumptions that appear throughout the different iterations of the square are truly innate to the concept of the square. They underline the universality of the satisfaction condition, and the existence of at least a model for which it holds.} in the traditional square, as explained by \cite{gantzounis}. However, while the satisfaction condition respects those relations, it does so as far as its field of application, meaning that if the mapping itself induces a model map that does not cover the whole of $Mod(\Sigma)$ the Opposition and Implication relations are generally not preserved.

\section{Preservation through Institution Comorphisms}

More interesting than the action of signature morphisms is the action of institution comorphisms - they encode the notion of "translation between different logical systems", and they do so in a formalized and uniform manner. The question this section investigates is "how do Aristotelian Relations and the traditional Square of Opposition map from one institution to another through institution comorphisms?" The results of this inquiry will be structurally similar to the one of the previous section, i.e the various relations are generally mapped similarly to the way they are mapped by signature morphisms inside an institution. However the means to derive those results is different. In the previous section we mainly used the expressions in the definition of the relations; it can easily be verified that the set-theoretic definitions of the Dual relations would achieve the same success. However, even if we consider both institutions to have boolean connectives, so that we can utilize the manipulations of the previous section, we have no general result of their preservation (in the syntactic level) between institutions, as we had between signatures. However, there is an available option in the semantic level through the satisfaction condition. Therefore, we will use the purely set-theoretic means of the \emph{Dual} relations, with no additional presuppositions (remember that even the existence of Boolean connectives is needed only to correlate the regular syntax-based relations with the Dual relations). Thus, even though the results will be structurally similar, we are presented with an opportunity to expose the utility of the institutional-exclusive definitions of the Dual opposition and implication relations. For simplicity, in this section we drop the term "dual", which is implied except explicitly stated otherwise.

\begin{definition}
\begin{itemize}
An institution comorphism $\Phi:\mathcal{I}\rightarrow\mathcal{J}$ consists of:
\item a functor $\Phi:Sig^\mathcal{I}\rightarrow Sig^\mathcal{J}$
\item a natural transformation $\alpha:Sen^\mathcal{I}\Rightarrow Sen^\mathcal{J}\circ\Phi$
\item a natural transformation $\beta: Mod^\mathcal{J}\circ\Phi^{op}\Rightarrow Mod^\mathcal{I}$
\item such that for any $\Phi(\Sigma)-$ model $M'$ and any $\Sigma-$sentence $e$ it holds that $M'\models^{\mathcal{J}}_{\Phi(\Sigma)} \alpha_\Sigma(e)$ iff $\beta_\Sigma(M')\models^{\mathcal{I}}_{\Sigma} e$
\end{itemize}
\end{definition}
\smallbreak
\begin{flushleft}
\textbf{Translating relations through institution comorphisms}
\end{flushleft}

Let an institution comorphism $\Phi:\mathcal{I}\rightarrow\mathcal{J}$ between institutions with boolean connectives, and two arbitrary $\Sigma-$sentences $\phi,\psi$ from $\mathcal{I}$ such that $\alpha_\Sigma(\phi), \alpha_\Sigma(\psi)$ are distinguishable and neither is a tautology or antilogy - those cases will be examined later. Given that $\beta_\Sigma$ is a total function, it holds that for any $M'\in |Mod^{\mathcal{J}}(\Phi(\Sigma))|$ there is a $M\in Mod^{\mathcal{I}}(\Sigma)$ such that $M=\beta_\Sigma(M')$.\par
Let $\phi,\psi$ be $\Sigma$-Contradictory, i.e $(\phi^*)^c=\psi^*$. Either $M\models_\Sigma^\mathcal{I}\phi$ or $M\models^\mathcal{I}_\Sigma \psi$ but not both. By satisfaction condition either $M'\models^{\mathcal{J}}_{\Phi(\Sigma)}\alpha_\Sigma(\phi)$ or $M'\models^{\mathcal{J}}_{\Phi(\Sigma)}\alpha_\Sigma(\psi)$ but not both. Therefore $(\alpha_\Sigma(\phi)^*)^c=\alpha_\Sigma(\psi)^*$ and $\alpha_\Sigma(\phi),\alpha_\Sigma(\psi)$ are $\Phi(\Sigma)$-Contradictory.\par
Let $\phi,\psi$ be $\Sigma$-Contrarian, i.e $(\phi^*)^c\cup(\psi^*)^c =|Mod^{\mathcal{I}}(\Sigma)|$ and $(\phi^*)^c\cap(\psi^*)^c \neq \emptyset$. Therefore $M\not\models^{\mathcal{I}}_\Sigma\phi$ or $M\not\models^{\mathcal{I}}_\Sigma\psi$ , by satisfaction condition $M'\not\models^{\mathcal{J}}_{\Phi(\Sigma)}\alpha_\Sigma(\phi)$ or $M'\not\models^{\mathcal{J}}_{\Phi(\Sigma)}\alpha_\Sigma(\psi)$, therefore $(\alpha_\Sigma(\phi)^*)^c\cup(\alpha_\Sigma(\psi)^*)^c =|Mod^{\mathcal{J}}(\Phi(\Sigma))|$. Also there exists an $M\in (\phi^*)^c\cap(\psi^*)^c$, therefore $M\not\models^{\mathcal{I}}_\Sigma\phi$ and $M\not\models^{\mathcal{I}}_\Sigma\psi$. If $M$ is a $\beta_\Sigma-$image of some model $M'$, by satisfaction condition $M'\in (\alpha_\Sigma(\phi)^*)^c\cap(\alpha_\Sigma(\psi)^*)^c$. If none such $M$ is a $\beta_\Sigma-$image of some model $M'$ then $(\alpha_\Sigma(\phi)^*)^c\cap(\alpha_\Sigma(\psi)^*)^c = \emptyset$ and therefore $(\alpha_\Sigma(\phi)^*)^c=(\alpha_\Sigma(\psi)^*)$. Therefore either $\alpha_\Sigma(\phi),\alpha_\Sigma(\psi)$ are $\Phi(\Sigma)$-Contrarian or $\Phi(\Sigma)$-Contradictory.\par
Let $\phi,\psi$ be $\Sigma$-Subcontrarian, i.e$(\phi^*)^c\cap(\psi^*)^c =\emptyset$ and $(\phi^*)^c\cup(\psi^*)^c \neq|Mod^{\mathcal{I}}(\Sigma)|$. Similarly to contrariety, the first condition yields $(\alpha_\Sigma(\phi)^*)^c\cap(\alpha_\Sigma(\psi)^*)^c =\emptyset$, while the second, implies the existence of an $M\in \phi^*\cap\psi^*$. If this $M$ is a $\beta_\Sigma-$image of an $M'$, then $M'\notin (\alpha_\Sigma(\phi)^*)^c\cup(\alpha_\Sigma(\psi)^*)^c$ and therefore $\alpha_\Sigma(\phi),\alpha_\Sigma(\psi)$ are $\Phi(\Sigma)-Subcontrarian$. If no such $M$ exists in $\beta_\Sigma(|Mod^{\mathcal{J}}(\Phi(\Sigma))|)$ then $(\alpha_\Sigma(\phi)^*)^c\cup(\alpha_\Sigma(\psi)^*)^c =|Mod^{\mathcal{J}}(\Phi(\Sigma))|$ and $\alpha_\Sigma(\phi),\alpha_\Sigma(\psi)$ are $\Phi(\Sigma)$-Contradictory.\par
Let $\phi,\psi$ be $\Sigma$-Non-Contradictory. Similarly to the conditions that yield the existence of a particular $M$ in $|Mod^\mathcal{I}(\Sigma)|$, the combination of possible states implies that $\Phi(\Sigma)-Contradiction,\, Contrariety,\, Subcontrariety,\, Non-Contradiction$ are all possible for $\alpha_\Sigma(\phi),\alpha_\Sigma(\psi)$.\newline\par
Implication relations can be treated in a similar fashion. If $\phi,\psi$ are in Bi-Implication then so are $\alpha_\Sigma(\phi),\alpha_\Sigma(\psi)$. If $\phi$ is superalternate to $\psi$, then either $\alpha_\Sigma(\phi)$ is also superalternate to $\alpha_\Sigma(\psi)$, or they are in bi-implication depending on the existence, or not (correspondingly) of a $\Sigma-$model $M\in \psi^*\setminus\phi^*$ in the $\beta_\Sigma-$image of $|Mod^\mathcal{J}(\Phi(\Sigma))|$. Similarly for the reverse relation. As for non-implication, it yields any of the implication relations, depending on the states that are produced by whether any $\Sigma-$model in $\phi^*\setminus\psi^*$ or $\psi^*\setminus\phi^*$ is in the $\beta_\Sigma-$image of $|Mod^\mathcal{J}(\Phi(\Sigma))|$ or not.

Therefore we encounter a situation similar to the one presented in signature morphisms internally in an institution, with the exception of being able to talk only for Dual relations. The arguments used here are obvious to replicate for that situation, due to the structural similarity of the satisfaction condition of an institution, and the condition of an institution comorphism. This condition actually serves the purpose of preserving the satisfaction condition among institutions. Therefore, the strength and the usefulness of the Dual relations are exhibited - we trade not being able to talk directly about purely syntactical entities, with treating the relations set-theoretically, and therefore independently of any concrete (particular) logic, and need not care if they map their operators in a desired way. 

\begin{flushleft}
\textbf{Transformations of the square}
\end{flushleft}

We consider that the definition of two distinguishable sentences being $\Sigma-$contradictory, is trivially equivalent to one being the $\Sigma-$semantic negation of the other. This equivalence implies that $\alpha_\Sigma$ preserving contradiction is equivalent to it preserving semantic negation.\par
Given a square defined on the contrariety of $\phi,\psi$, the corresponding opposition relation of $\alpha_\Sigma(\phi),\alpha_\Sigma(\psi)$ is either contrariety or contradiction. In the case of contrariety, the contradictions of $\phi,\lnot\phi$ and $\psi,\lnot\psi$ imply, respectively, the contradictions of $\alpha_\Sigma(\phi),\alpha_\Sigma(\lnot\phi)$ and $\alpha_\Sigma(\psi),\alpha_\Sigma(\lnot\psi)$. The rest of the square follows easily, and in this case, the original square is \emph{preserved}.\par
\begin{tikzcd}
\phi \arrow[dd] \arrow[rr, no head, dashed] \arrow[rrdd, no head] &  & \psi \arrow[dd] \arrow[lldd, no head] &  & \alpha_\Sigma(\phi) \arrow[rrdd, no head] \arrow[dd] \arrow[rr, no head, dashed] &  & \alpha_\Sigma(\psi) \arrow[lldd, no head] \arrow[dd] \\
                                                                  &  & {} \arrow[rr, "\Phi"]                 &  & {}                                                                               &  &                                                      \\
\lnot\psi \arrow[rr, no head, dotted]                             &  & \lnot\phi                             &  & \alpha_\Sigma(\lnot\psi) \arrow[rr, no head, dotted]                             &  & \alpha_\Sigma(\lnot\phi)                            
\end{tikzcd}
\par
In the case of contradiction, the contradictions of $\alpha_\Sigma(\phi),\alpha_\Sigma(\lnot\phi)$ are implied the same way as above. $\alpha_\Sigma(\lnot\phi),\alpha_\Sigma(\lnot\psi)$ can also be shown to be contradictory in the following manner: Let $M'\in\alpha_\Sigma(\lnot\psi)^*$, therefore by $\Phi(\Sigma)-contradiction$, $M'\notin\alpha_\Sigma(\psi)^*$. Again by $\Phi(\Sigma)-contradiction$, the above implies $M'\in\alpha_\Sigma(\phi)^*$, which implies that $M'\notin\alpha_\Sigma(\lnot\phi)^*$. This holds also in reverse direction similarly, and a model not in any of the two model sets does not exist because $\alpha_\Sigma(\phi), \alpha_\Sigma(\psi)$ are $\Phi(\Sigma)- contradictory$. Finally, it follows that $\alpha_\Sigma(\phi), \alpha_\Sigma(\lnot\psi)$ are in $\Phi(\Sigma)-bi-implication$, as are $\alpha_\Sigma(\psi), \alpha_\Sigma(\lnot\phi)$.
\par
\begin{tikzcd}
\phi \arrow[dd] \arrow[rr, no head, dashed] \arrow[rrdd, no head] &  & \psi \arrow[dd] \arrow[lldd, no head] &  & \alpha_\Sigma(\phi) \arrow[rrdd, no head] \arrow[dd, shift left] \arrow[rr, no head] &  & \alpha_\Sigma(\psi) \arrow[lldd, no head] \arrow[dd, shift right] \\
                                                                  &  & {} \arrow[rr, "\Phi"]                 &  & {}                                                                                   &  &                                                                   \\
\lnot\psi \arrow[rr, no head, dotted]                             &  & \lnot\phi                             &  & \alpha_\Sigma(\lnot\psi) \arrow[rr, no head] \arrow[uu, shift left]                  &  & \alpha_\Sigma(\lnot\phi) \arrow[uu, shift right]                 
\end{tikzcd}
\par
Given a square defined on the subalternation of $\phi$ to $\psi$, the corresponding relation of the images is either subalternation or bi-implication. In the case that $\alpha_\Sigma(\phi)$ is $\Phi(\Sigma)$-superalternate to $\alpha_\Sigma(\psi)$: the diagonals are $\Phi(\Sigma)-contradictions$ as contradiction is preserved through $\alpha_\Sigma$, $\alpha_\Sigma(\lnot\psi)$ is $\Phi(\Sigma)$-superalternate to $\alpha_\Sigma(\lnot\phi)$ as $\alpha_\Sigma(\phi)^*\subseteq \alpha_\Sigma(\psi)^*$ implies $\alpha_\Sigma(\lnot\psi)^*=(\alpha_\Sigma(\psi)^*)^c \subseteq (\alpha_\Sigma(\phi)^*)^c = \alpha_\Sigma(\lnot\phi)^*$, the equalities derived from the (Dual) contradiction relations. By simple set-theoretic computations one can see that $\alpha_\Sigma(\phi)^*\cap \alpha_\Sigma(\lnot\psi)^*=\emptyset$ and $(\alpha_\Sigma(\phi)^*\cup \alpha_\Sigma(\lnot\psi)^*)^c= (\alpha_\Sigma(\psi)^*\setminus \alpha_\Sigma(\phi)^*)\neq \emptyset$ therefore $\alpha_\Sigma(\phi), \alpha_\Sigma(\lnot\psi)$ are in $\Phi(\Sigma)-contrariety$. Similarly $\alpha_\Sigma(\psi), \alpha_\Sigma(\lnot\phi)$ are in $\Phi(\Sigma)-subcontrariety$.

\begin{tikzcd}
\phi \arrow[rrdd, no head] \arrow[rr, no head, dashed] \arrow[dd] &  & \lnot\psi \arrow[lldd, no head] \arrow[dd] &  & \alpha_\Sigma(\phi) \arrow[rrdd, no head] \arrow[rr, no head, dashed] \arrow[dd] &  & \alpha_\Sigma(\lnot\psi) \arrow[lldd, no head] \arrow[dd] \\
                                                                  &  & {} \arrow[rr, "\Phi"]                      &  & {}                                                                               &  &                                                           \\
\psi \arrow[rr, no head, dotted]                                  &  & \lnot\phi                                  &  & \alpha_\Sigma(\psi) \arrow[rr, no head, dotted]                                  &  & \alpha_\Sigma(\lnot\phi)                                 
\end{tikzcd}

In the case that $\alpha_\Sigma(\phi),\alpha_\Sigma(\psi)$ are in $\Phi(\Sigma)$-bi-implication: The diagonals are similarly $\Phi(\Sigma)$-contradictions. By the $\Phi(\Sigma)$-contradictions/bi-implication already established $(\alpha_\Sigma(\lnot\phi)^*)^c = \alpha_\Sigma(\phi)^* = \alpha_\Sigma(\psi)^* = (\alpha_\Sigma(\lnot\psi)^*)^c$ and therefore $\alpha_\Sigma(\lnot\phi)^*=\alpha_\Sigma(\lnot\psi)^*$, therefore $\alpha_\Sigma(\lnot\phi),\alpha_\Sigma(\lnot\psi)$ are in $\Phi(\Sigma)$-bi-implication. Finally, $\alpha_\Sigma(\phi)^*= (\alpha_\Sigma(\lnot\phi)^*)^c= (\alpha_\Sigma(\lnot\psi)^*)^c$ implies $\Phi(\Sigma)$-contradiction between $\alpha_\Sigma(\phi),\alpha_\Sigma(\lnot\psi)$ (similarly for $\psi,\lnot\phi$).

\begin{tikzcd}
\phi \arrow[rrdd, no head] \arrow[rr, no head, dashed] \arrow[dd] &  & \lnot\psi \arrow[lldd, no head] \arrow[dd] &  & \alpha_\Sigma(\phi) \arrow[rrdd, no head] \arrow[rr, no head] \arrow[dd, shift left] &  & \alpha_\Sigma(\lnot\psi) \arrow[lldd, no head] \arrow[dd, shift right] \\
                                                                  &  & {} \arrow[rr, "\Phi"]                      &  & {}                                                                                   &  &                                                                        \\
\psi \arrow[rr, no head, dotted]                                  &  & \lnot\phi                                  &  & \alpha_\Sigma(\psi) \arrow[rr, no head] \arrow[uu, shift left]                       &  & \alpha_\Sigma(\lnot\phi) \arrow[uu, shift right=2]                    
\end{tikzcd}
\begin{flushleft}
\textbf{Mappings to the same sentence}
\end{flushleft}

As in the previous section, mapping two $\Sigma-$sentences $\phi,\psi$ to one $\Phi(\Sigma)-$sentence $\alpha_\Sigma(\phi) = \chi = \alpha_\Sigma(\psi)$ presents some special limit cases. Similarly to the previous case, satisfaction conditions impose the condition that $\phi\equiv\psi$ in $|\beta_\Sigma(Mod^\mathcal{J}(\Phi(\Sigma))|\subseteq |Mod^\mathcal{I}(\Sigma)|$. Therefore if $\phi,\psi$ are:
\begin{itemize}
    \item $\Sigma-$Contradictory, they cannot be mapped to the same $\Phi(\Sigma)-$sentence, as $\phi^*\cap\psi^* = \emptyset$ and $(\phi^*)^c\cap(\psi^*)^c = \emptyset$ (provided that $|Mod^\mathcal{J}(\Phi(\Sigma))|\neq\emptyset$).
    \item $\Sigma-$Contrarian, their image $\chi$ is a $\Phi(\Sigma)-antilogy$, as $\phi^*\cap\psi^* = \emptyset$ and $(\phi^*)^c\cap(\psi^*)^c \neq \emptyset$.
    \item $\Sigma-$Subcontrarian, their image $\chi$ is a $\Phi(\Sigma)-tautology$, as $\phi^*\cap\psi^* \neq \emptyset$ and $(\phi^*)^c\cap(\psi^*)^c = \emptyset$.
    \item $\Sigma-$Non-Contradictory, their image $\chi$ may be $\Phi(\Sigma)-tautology$, $\Phi(\Sigma)-antilogy$, or $\Phi(\Sigma)-contingency$, as $\phi^*\cap\psi^* \neq \emptyset$ and $(\phi^*)^c\cap(\psi^*)^c \neq \emptyset$.
    \item in $\Sigma-$Subalternation (same for $\Sigma-$Superalternation), their image $\chi$ may be $\Phi(\Sigma)-tautology$, $\Phi(\Sigma)-antilogy$, or $\Phi(\Sigma)-contingency$.
    \item in $\Sigma-$Bi-Implication, or $\Sigma-$Non-Implication, their image $\chi$ may be $\Phi(\Sigma)-tautology$, $\Phi(\Sigma)-antilogy$, or $\Phi(\Sigma)-contingency$.
\end{itemize}

The various possible combinations of opposition relations with implication relations for contingencies, tautologies, and antilogies to their negations imply the same behavior for the square (at the level of Dual relations) as in the previous section.

\subsection*{Acknowledgements}
We would like to thank Asterios Gkantzounis and Evangelos Plithas for their helpful comments.\newline
The first author was supported by NTUA E.L.K.E PhD scholarship.
\end{document}